\documentclass[11pt,a4paper]{article}

\usepackage[T1]{fontenc}
\usepackage{lmodern,amsmath,amssymb,amsthm}
\usepackage{graphicx}
\usepackage[margin=27mm]{geometry}
\usepackage{microtype}
\usepackage[hidelinks]{hyperref}
\usepackage{ifthen}
\newboolean{extendedproofs}
\setboolean{extendedproofs}{false}

\newtheorem{theorem}{Theorem}[section]
\newtheorem{proposition}[theorem]{Proposition}
\newtheorem{corollary}[theorem]{Corollary}

\theoremstyle{remark}
\newtheorem{remark}[theorem]{Remark}

\newcommand{\dd}{\,\mathrm d}
\newcommand{\E}{\mathbb E}
\newcommand{\Pp}{\mathbb P}
\newcommand{\R}{\mathbb R}

\title{From stochastic patch dynamics to Levins' time-dependent\\
metapopulation model}
\author{Philip K. Pollett\thanks{School of Mathematics and Physics,
The University of Queensland, Brisbane, Queensland 4072, Australia.
Email: pkp@maths.uq.edu.au}}
\date{}

\begin{document}
\maketitle

\begin{abstract}
We derive Levins' time-dependent metapopulation model from a
birth--death process with time-dependent colonisation and local
extinction rates. If $Y_n(t)$ denotes the number of occupied patches
among $n$ available patches, then, under suitable initial conditions,
$X_n=Y_n/n$ converges in probability as $n$ tends to infinity, uniformly
on every fixed finite time interval, to the solution of the
time-dependent Levins equation. A functional central limit theorem
yields a Gaussian approximation to the finite-patch fluctuations around
that deterministic trajectory when the limiting initial fluctuation is
Gaussian. The limiting equation belongs to the Verhulst logistic family
and can be solved explicitly after a reciprocal transformation. For
periodically varying colonisation and extinction rates, the
deterministic equation reveals a sharp threshold between extinction and
persistence and, in the persistent regime, a unique attracting positive
periodic solution. Along that periodic trajectory, the fluctuation limit
has a unique attracting periodic family of Gaussian marginal laws. We
also explain why, under strictly positive, continuous periodic rates,
deterministic persistence is consistent with the almost-sure eventual
extinction of every finite system. The results connect Levins' original
interest in temporal environmental variation with stochastic limit
theory and clarify the distinct roles of deterministic persistence,
finite-patch fluctuations and eventual regional extinction.
\end{abstract}



\section{Introduction}\label{sec:introduction}

The equation
\begin{equation}\label{eq:autonomouslevins}
 \dot x=cx(1-x)-ex
\end{equation}
is conventionally known as the Levins metapopulation model (see, for
example, \cite{HanskiGilpin1991}). Here $x$ is the proportion of
suitable habitat patches occupied by a species, $c$ is a colonisation
coefficient and $e$ is a local extinction coefficient. If $c\le e$ and
$c+e>0$, every solution in $[0,1]$ tends to zero; if $c>e$, every
positive solution tends to the equilibrium $x^*=1-e/c$. If $c=e=0$,
every solution is constant. The equation is a standard starting point
for the mathematical study of metapopulations.

This familiar autonomous formulation does not convey the full scope of
Levins' original programme. Levins~\cite{Levins1969} studied populations
subject to environmental variation and its implications for biological
control. He considered temporal variation in extinction and predation,
related migration--extinction dynamics to local logistic population
dynamics, and used a reciprocal transformation to integrate his logistic
equation with time-dependent coefficients. Hanski and
Gilpin~\cite{HanskiGilpin1991} likewise identify the effect of temporal
variation in extinction on regional abundance and pest-control policy as
an important, but subsequently neglected, part of this work. The equation studied here thus recovers an aspect of Levins' original
analysis. Our purpose is to derive this
time-dependent equation from the stochastic dynamics of a finite
collection of habitat patches and to quantify the fluctuations in the
finite-patch model.

Levins also treated environmental variation probabilistically. He argued
that, when the extinction rate fluctuates randomly in time, the number
of occupied sites should itself have a probability distribution and used
a diffusion approximation to describe its large-$t$ density. Our source
of randomness is different. We take the time-dependent rates $c(t)$ and
$e(t)$ to be prescribed, and model colonisation and extinction as random
events. The resulting stochasticity is therefore demographic rather than
environmental; we are not reconstructing Levins' environmental
diffusion.

The equation belongs to an older mathematical tradition.
Verhulst~\cite{Verhulst1845} proposed
\[
 M\frac{\dd p}{\dd t}=mp-np^2,
 \qquad
 M=\log_{10}e.
\]
He obtained this equation by assuming that the per-capita rate of
population increase decreases linearly with population size, thereby
introducing a quadratic retarding term. He integrated the equation and
called the resulting curve \emph{logistic}. He calibrated the model using
demographic data from Belgium and France and also considered alternative
retarding functions. We return to this modelling perspective in
Section~\ref{sec:history}.

Equation~\eqref{eq:autonomouslevins} is a Verhulst equation under a
patch-occupancy interpretation, with net linear coefficient $c-e$ and
quadratic coefficient $c$. For historical context, the same scalar
equation also arises in the constant-population
susceptible--infective--susceptible (SIS) model associated with Kermack
and McKendrick's 1932 study of endemicity in
epidemics~\cite{KermackMcKendrick1932}. If $x$ is the infected fraction,
the SIS equation has the form
\[
 \dot x=(\beta N)x(1-x)-\gamma x,
\]
and hence agrees with~\eqref{eq:autonomouslevins} when $c=\beta N$ and
$e=\gamma$. Thus infection and recovery play the same mathematical roles
as colonisation and local extinction. Throughout this paper, however, we adopt the metapopulation
interpretation: $Y_n(t)$ is the number of occupied
patches and $X_n(t)=Y_n(t)/n$ is the occupied fraction.

When colonisation and extinction vary with time, the corresponding
equation is
\begin{equation}\label{eq:nonautonomouslevins}
 \dot x(t)=c(t)x(t)\{1-x(t)\}-e(t)x(t)
          =\{c(t)-e(t)\}x(t)-c(t)x(t)^2.
\end{equation}
We call~\eqref{eq:nonautonomouslevins} the \emph{time-dependent Levins
model}. Recent work by Bustamante and Robledo~\cite{BustamanteRobledo2026} develops a deterministic
persistence--extinction theory for this equation. They formulate
persistence and extinction criteria in terms of the lower and upper Bohl
exponents of the net growth rate $c-e$, thereby extending the
classical threshold condition $c>e$ to genuinely time-dependent
environments. A positive lower Bohl exponent yields uniform persistence
and attraction towards a positive time-dependent solution, whereas a
negative upper Bohl exponent gives exponential convergence to zero.
Their analysis also identifies an intermediate regime in which neither
criterion is decisive and establishes robustness under deterministic
perturbations together with extensions incorporating propagule rain and
rescue effects.

Our concern is complementary. We derive the time-dependent Levins
equation from a finite stochastic patch-occupancy process and analyse
the resulting finite-patch fluctuations. If there are $j$ occupied patches
at time $t$, the possible transitions are
\begin{alignat*}{2}
 j&\to j+1
 &\quad&\text{at rate }c(t)j\left(1-\frac{j}{n}\right),\\
 j&\to j-1
 &&\text{at rate }e(t)j.
\end{alignat*}
The upward rate expresses colonisation through occupied--empty
encounters, while the downward rate represents per-capita local
extinction.

Under the hypotheses stated below, we prove that, for every fixed $T<\infty$,
\[
 \sup_{0\le t\le T}|X_n(t)-x(t)|\xrightarrow{\Pp}0,
\]
where $x$ solves~\eqref{eq:nonautonomouslevins}. Thus the time-dependent
Levins equation emerges from the finite occupancy process on every fixed
time interval. At the next order, $\sqrt n(X_n-x)$ converges to the
diffusion $Z$ satisfying
\[
 \dd Z(t)=\bigl[c(t)\{1-2x(t)\}-e(t)\bigr]Z(t)\,\dd t
 +\sqrt{c(t)x(t)\{1-x(t)\}+e(t)x(t)}\,\dd W(t),
\]
with $Z(0)=Z_0$. If $Z_0$ is Gaussian, then the diffusion is a Gaussian
process with explicitly computable mean and covariance functions,
providing a tractable approximation to finite-patch variability. In
the constant-coefficient case, the law of large numbers recovers the
standard stochastic SIS limit stated in~\cite[Theorem~1]{Pollett2024},
while the central limit theorem reduces to the classical
density-dependent fluctuation limit of Kurtz~\cite{Kurtz1971}. 
For periodic rates in the persistence regime, we also identify the
large-$t$ marginal laws of the limiting fluctuation process along the
positive periodic deterministic trajectory.

Etienne~\cite{Etienne2002} derived the autonomous Levins equation from a
finite birth--death occupancy model by closing the mean equation and
examined when the resulting deterministic approximation is accurate.
His broader purpose was to scrutinise the assumptions of the autonomous
model, including patch number, local dynamics, patch heterogeneity,
spatial structure, colonisation mechanisms and correlated extinction.
The present analysis differs in three respects: the finite process is
time-inhomogeneous, the large-system limit is obtained without moment
closure, and the fluctuations around that limit are analysed
rigorously.

Both limits concern fixed finite time intervals as $n$ tends to
infinity. For each fixed finite~$n$, however, absorption at zero occurs
almost surely under suitable long-time conditions on the rates, including
the positive periodic-rate assumptions considered below. Thus a positive
equilibrium or periodic orbit may describe typical occupancy over ecological
time scales even though the finite system eventually becomes extinct.
The results distinguish three levels of description: the deterministic
occupancy profile, the finite-patch fluctuations about it, and eventual
regional extinction.

The remainder is organised as follows. Section~\ref{sec:history}
discusses the Verhulst and Levins formulations. Section~\ref{sec:model}
defines our $n$-patch stochastic model. Section~\ref{sec:lln} states the
functional law of large numbers, and Section~\ref{sec:verhulst} analyses
the resulting nonautonomous Verhulst equation. Section~\ref{sec:clt}
establishes the Gaussian approximation. Section~\ref{sec:periodic}
specialises the deterministic and Gaussian approximation results to
periodic coefficients and illustrates the approximations numerically.
Section~\ref{sec:longtime} relates the fixed-time stochastic limits to
deterministic long-time theory and eventual finite-system absorption.
Section~\ref{sec:discussion} discusses the scope of the model and
possible extensions. The technical proofs of the two main limit theorems are
deferred to the appendices; shorter proofs are given in the text.

\section{From Verhulst to Levins}\label{sec:history}

\subsection{Verhulst's population modelling}

Verhulst's memoir, read to the Royal Academy of Brussels on 30 November
1844 and published the following year, begins with Malthusian geometric
growth and introduces a reduction in the per-capita growth coefficient
as population increases. Under the simplest, linear reduction he obtains
\begin{equation}\label{eq:verhulstoriginal}
 M\dot p=mp-np^2.
\end{equation}
He calls the corresponding curve logistic and studies its horizontal
asymptote, its point of inflection at half the limiting population, its
symmetry about that point, and methods for fitting it to observations.
He also treats the retarding function as a modelling choice and
considers alternatives. The historical contribution is therefore not
only the famous differential equation, but a recognisably modern
programme: propose a mechanism, derive its qualitative consequences,
estimate its parameters, compare it with imperfect data, and remain
alert to competing functional forms.

After division by $M$ and relabelling the coefficients,
equation~\eqref{eq:verhulstoriginal} has the form
$\dot p=ap-bp^2$, or $\dot p=bp(a/b-p)$ when $b\ne0$.
The autonomous Levins equation is obtained by setting $a=c-e$ and $b=c$.
The state variable and biological interpretation are different, but the
mathematical mechanism is the same: linear growth when occupancy is rare,
retarded by a quadratic term as empty habitat becomes scarce.

\subsection{Levins' migration--extinction interpretation}

Levins~\cite{Levins1969} considers $N$ local populations among $T$ sites,
with migration into vacant sites and extinction of occupied sites. In
density notation, his migration--extinction equation is the
logistic equation~\eqref{eq:autonomouslevins}. This regional interpretation
is the conceptual innovation that allows local extinction to coexist with
persistence of the collection of populations.

The same paper is explicitly about environmental heterogeneity in space
and time. Levins considers variation in extinction and predation,
discusses how its temporal pattern affects control, and writes for a
local population an equation formally identical to the
migration--extinction equation. His Appendix uses the substitution
$y=1/x$ to solve the resulting logistic equation when its coefficients
vary. The familiar convention of reserving the name ``Levins model''
for the autonomous equation is useful, but it narrows the original
programme.

\section{The finite stochastic occupancy process}\label{sec:model}

Assume that $c$ and $e$ are nonnegative, measurable and locally
essentially bounded (they need not yet be continuous).
For each $n\geq 1$, $(Y_n(t),\, t\geq 0)$ 
is the time-inhomogeneous birth--death process
on $\{0,1,\ldots,n\}$ with off-diagonal transition rates
\begin{align*}
 q^{(n)}_{j,j+1}(t)&=c(t)j\left(1-\frac jn\right),
 &&0\le j<n,\\
 q^{(n)}_{j,j-1}(t)&=e(t)j,
 &&1\le j\le n.
\end{align*}
State $0$ is absorbing. $X_n(t)=Y_n(t)/n$ is the proportion of occupied
patches.

In the terminology of Hanski and Gilpin \cite{HanskiGilpin1991}, this is
a \emph{stochastic occupancy model}: local population size is suppressed, each
patch is classified only as vacant or occupied, and the aggregate state
is the number of occupied patches. The stochastic formulation
nevertheless retains information absent from the deterministic scalar
equation, because it records finite-system fluctuations and eventual
regional extinction.

Let $N_1,N_2$ be independent unit-rate Poisson processes, independent of
$Y_n(0)$. The standard
Poisson random-time-change representation for continuous-time Markov
chains with time-dependent intensities
\cite[Eq.~(5.4)]{AndersonKurtz2015} gives
\begin{equation}
 X_n(t)=X_n(0)+\frac1nN_1\left(n\int_0^t
 c(s)X_n(s)\{1-X_n(s)\}\,\dd s\right)
 -\frac1nN_2\left(n\int_0^t e(s)X_n(s)\,\dd s\right).
 \label{eq:timechange}
\end{equation}
Compensating the Poisson processes in~\eqref{eq:timechange}, that is,
writing $\widetilde N_i(u)=N_i(u)-u$, gives
\begin{equation}\label{eq:semimartingale}
 X_n(t)=X_n(0)+\int_0^t F(s,X_n(s))\,\dd s+M_n(t),
\end{equation}
where $F(t,x)=c(t)x(1-x)-e(t)x$ and
\[
M_n(t)=\frac1n\widetilde N_1\left(n\int_0^t c(s)X_n(s)\{1-X_n(s)\}\,\dd s\right)-\frac1n\widetilde N_2\left(n\int_0^t e(s)X_n(s)\,\dd s\right).
\]
Since $0\leq X_n\leq1$ and $c$ and $e$ are locally essentially bounded,
the integrated intensities are bounded on every finite time interval;
hence the compensated time-changed Poisson processes, and therefore
$M_n$, are square-integrable martingales. The compensated upward and
downward counting processes have no simultaneous jumps and hence have
zero predictable cross-variation. Therefore,
\begin{equation}\label{eq:bracketMn}
 \langle M_n\rangle(t)=\frac1n\int_0^t
 \{c(s)X_n(s)(1-X_n(s))+e(s)X_n(s)\}\,\dd s.
\end{equation}
This representation separates the deterministic drift from the
demographic noise and is the basis of both limit theorems.

\section{Functional law of large numbers}\label{sec:lln}

For $x_0\in[0,1]$, consider
\begin{equation}\label{eq:integralode}
 x(t)=x_0+\int_0^tF(s,x(s))\,\dd s.
\end{equation}
For $x,y\in[0,1]$,
\[
 |F(t,x)-F(t,y)|
 \le \{c(t)+e(t)\}|x-y|.
\]
Since $c$ and $e$ are measurable and locally essentially bounded, the
Carath\'eodory existence-and-uniqueness theorem
\cite[Supplement~II to Section~10]{Walter1998}
gives a unique absolutely continuous local solution.
Moreover, $F(t,0)=0$ and
$F(t,1)=-e(t)\le0$, so a solution starting in $[0,1]$ remains in
$[0,1]$. Consequently, the solution is defined for all $t\ge 0$.

\begin{theorem}[Functional law of large numbers]\label{thm:lln}
Suppose that $c$ and $e$ are nonnegative, measurable and locally
essentially bounded, and that
\[
 X_n(0)\xrightarrow{\Pp}x_0\in[0,1].
\]
Then, for every $T<\infty$,
\begin{equation}\label{eq:lln}
 \sup_{0\le t\le T}|X_n(t)-x(t)|\xrightarrow{\Pp}0.
\end{equation}
Moreover,
\begin{equation}\label{eq:l2lln}
 \E\left[\sup_{0\le t\le T}|X_n(t)-x(t)|^2\right]
 \to0.
\end{equation}
\end{theorem}

\noindent The proof uses the semimartingale
representation~\eqref{eq:semimartingale}. The predictable quadratic
variation in~\eqref{eq:bracketMn} and Doob's inequality show that the
martingale term vanishes in mean square, uniformly on each fixed finite
time interval.
The Lipschitz condition on the drift and Gronwall's inequality then give
the asserted uniform convergence; the same estimates yield the
mean-square convergence in~\eqref{eq:l2lln}. The full proof is given in
Appendix~\ref{app:llnproof}.

\begin{remark}[Connection with moment closure]
The moment-equation derivation of Etienne~\cite{Etienne2002} starts from
the finite birth--death occupancy model and obtains the deterministic
Levins equation by neglecting the variance term. In the present notation,
the function $t\mapsto\E X_n(t)$ is absolutely continuous, and its
derivative satisfies, for almost every $t$,
\begin{align}
 \frac{\dd}{\dd t}\E X_n(t)
 &=c(t)\E\{X_n(t)(1-X_n(t))\}-e(t)\E X_n(t)
 \notag\\
 &=c(t)\E X_n(t)\{1-\E X_n(t)\}
   -e(t)\E X_n(t)-c(t)\operatorname{Var}(X_n(t)).
 \label{eq:meanfinite}
\end{align}
Discarding the final term is the simplest form of moment closure. By
contrast, Theorem~\ref{thm:lln} establishes the deterministic equation
as a large-system limit, through uniform convergence in probability of
$X_n$ to $x$ on each fixed finite time interval.
\end{remark}

\ifthenelse{\boolean{extendedproofs}}{
\begin{remark}[Student guide to the proof of Theorem~\ref{thm:lln}]
The proof has three ingredients.

\smallskip
\noindent\emph{1. Separate drift from noise.}
The random-time-change representation gives
\[
 X_n(t)=X_n(0)+\int_0^tF(s,X_n(s))\,\dd s+M_n(t).
\]
The deterministic solution satisfies the same equation without $M_n$.
Thus the entire problem is reduced to showing that the martingale $M_n$
is small and then controlling how errors propagate through the drift.

\smallskip
\noindent\emph{2. Show that the martingale is of order $n^{-1/2}$.}
Every jump of $X_n$ has size $1/n$, whereas the total jump rate is of
order $n$. Consequently its predictable quadratic variation is of order
$n(1/n)^2=1/n$ on each fixed time interval. More explicitly,
\[
 \langle M_n\rangle(T)
 =\frac1n\int_0^T
 \{c(s)X_n(s)(1-X_n(s))+e(s)X_n(s)\}\,\dd s
 \le \frac{K_T}{n}
\]
for a finite constant $K_T$. Doob's inequality therefore gives
\[
 \E\sup_{t\le T}|M_n(t)|^2\le \frac{4K_T}{n}.
\]
Hence the accumulated random error vanishes on every fixed interval.

\smallskip
\noindent\emph{3. Apply Gronwall's inequality.}
Subtracting the two integral equations and using the Lipschitz bound for
$F$ gives
\[
 |X_n(t)-x(t)|
 \le |X_n(0)-x_0|+\sup_{u\le T}|M_n(u)|
      +L_T\int_0^t|X_n(s)-x(s)|\,\dd s.
\]
Gronwall's inequality converts this into a uniform pathwise estimate.
The convergence in probability follows because both terms preceding the
integral tend to zero in probability. 
Since $X_n(0)$ and $x_0$ lie in $[0,1]$, convergence in probability of
the initial conditions also implies convergence in mean square.
Squaring the estimate and using the Doob bound therefore gives the
asserted $L^2$ convergence.

The fixed time horizon is essential. The estimate does not describe the
rare fluctuation that eventually takes a fixed finite system to~$0$.
\end{remark}
}{ }

\section{The nonautonomous Verhulst equation}\label{sec:verhulst}

Put $r(t)=c(t)-e(t)$, $R(t)=\int_0^tr(s)\,\dd s$.
For a positive solution of~\eqref{eq:nonautonomouslevins}, set $z=1/x$.
Then
\begin{equation}\label{eq:reciprocal}
 z'(t)=-r(t)z(t)+c(t),
\end{equation}
a linear equation. Variation of constants gives
\begin{equation}\label{eq:zsolution}
 z(t)=e^{-R(t)}
 \left\{z(0)+\int_0^tc(s)e^{R(s)}\,\dd s\right\}.
\end{equation}
Equivalently,
\begin{equation}\label{eq:xsolution}
 x(t)=
 \frac{x_0e^{R(t)}}
 {1+x_0\int_0^tc(s)e^{R(s)}\,\dd s}.
\end{equation}
This is the reciprocal calculation used by Levins for
time-dependent logistic population control, written in our notation.

Formula~\eqref{eq:xsolution} gives the solution for arbitrary
time-dependent rates, but does not by itself reduce the long-time
behaviour to the sign of a single constant parameter. We first record
how solutions depend on their initial conditions. In
Section~\ref{sec:periodic}, periodicity will permit a complete
classification in terms of the mean net growth rate over one
environmental cycle.

\begin{proposition}[Dependence on initial conditions]\label{prop:order}
Let $x(t;x_0)$ denote the solution starting from $x_0>0$. If
$0<x_0<y_0\le 1$, then $0<x(t;x_0)<x(t;y_0)\le 1$
for every $t>0$. Moreover,
\begin{equation}\label{eq:reciprocalcontract}
 \frac1{x(t;x_0)}-\frac1{x(t;y_0)}
 =e^{-R(t)}\left(\frac1{x_0}-\frac1{y_0}\right).
\end{equation}
\end{proposition}

\begin{proof}
Formula~\eqref{eq:zsolution} shows that both reciprocal solutions are
positive. Subtracting the two instances of that formula gives
\[
 z(t;x_0)-z(t;y_0)
 =e^{-R(t)}\left(\frac1{x_0}-\frac1{y_0}\right)>0.
\]
Since reciprocation reverses order on $(0,\infty)$, positivity and
preservation of order follow. The upper bound follows because solutions
starting in $[0,1]$ remain in $[0,1]$.
\end{proof}

Formula~\eqref{eq:reciprocalcontract} shows precisely how the net growth
rate $r=c-e$ controls dependence on initial conditions in reciprocal
coordinates: the difference tends to zero if and only if
$R(t)\to+\infty$. Bustamante and Robledo~\cite{BustamanteRobledo2026}
develop a more general deterministic theory in terms of the lower and
upper Bohl exponents of~$r$. Their criteria give uniform persistence when
the lower exponent is positive and exponential extinction when the upper
exponent is negative, while also isolating the intermediate regime in
which these conditions do not decide between the possible behaviours.
For periodic coefficients the two Bohl exponents coincide, and the
resulting classification is elementary and complete.

\ifthenelse{\boolean{extendedproofs}}{
\begin{remark}[Student guide to Proposition~\ref{prop:order}]
The reciprocal variable $z=1/x$ is useful because the nonlinear equation
for $x$ becomes the linear equation
\[
 z'=-rz+c.
\]
For two initial values $0<x_0<y_0$, the forcing term $c$ is the same and
therefore cancels when the two linear equations are subtracted. This gives
\[
 z(t;x_0)-z(t;y_0)
 =e^{-R(t)}\{x_0^{-1}-y_0^{-1}\}>0.
\]
Since reciprocation reverses order on $(0,\infty)$, we obtain
$x(t;x_0)<x(t;y_0)$. Formula~\eqref{eq:reciprocalcontract} records more
than order: it gives the exact factor governing dependence on the initial
condition in reciprocal coordinates. This difference tends to zero if and
only if $R(t)\to+\infty$.
\end{remark}
}{ }

\section{Gaussian fluctuations}\label{sec:clt}

For the fluctuation limit we assume that the coefficient functions are
continuous, to simplify the description of the parameters of the limiting
process. The martingale argument itself needs only measurable, locally
essentially bounded rates, since its limiting quadratic variation is an
integral of a locally bounded function and is therefore continuous. Define
\begin{align}
 a(t)&=\partial_xF(t,x(t))
     =c(t)\{1-2x(t)\}-e(t),\label{eq:alinear}\\
 \sigma^2(t)&=c(t)x(t)\{1-x(t)\}+e(t)x(t).
 \label{eq:sigma}
\end{align}

\begin{theorem}[Functional central limit theorem]\label{thm:clt}
Suppose that $c$ and $e$ are nonnegative and continuous, that
$x_0\in[0,1]$ is deterministic, that $X_n(0)$ is independent of the Poisson processes driving the transitions
of $Y_n$, and that
\[
 Z_n(0):=\sqrt n\{X_n(0)-x_0\}\Rightarrow Z_0.
\]
Then, for every $T<\infty$,
\[
 Z_n:=\sqrt n(X_n-x)\Rightarrow Z
 \quad\text{in }D([0,T]),
\]
where $D([0,T])$ is the usual space of real-valued càdlàg
functions on $[0,T]$, equipped with the Skorokhod $J_1$ topology,
and $Z$ is the unique continuous solution of the stochastic differential
equation (SDE)
\begin{equation}\label{eq:limitsde}
 \dd Z(t)=a(t)Z(t)\,\dd t+\sigma(t)\,\dd W(t),
 \qquad Z(0)=Z_0.
\end{equation}
Here the Brownian motion $W$ may be taken independent of $Z_0$. If $Z_0$ is
Gaussian, then $Z$ is a Gaussian process.
\end{theorem}

\begin{remark}[Connection with the standard density-dependent CLT]
The conclusion is the time-inhomogeneous analogue of the standard
central limit theorem for density-dependent population processes; see
\cite[Chapter~11, Theorem~2.3]{EthierKurtz1986}. That theorem does not
apply directly here because the transition rates depend explicitly on
time and because the limiting initial fluctuation $Z_0$ could be a
random variable. The time dependence enters through the predictable
quadratic variation and the linearised drift, which must be evaluated
along the nonautonomous trajectory $x$. The random initial condition
requires joint convergence of the initial fluctuation and the martingale
term, together with identification of their independence in the limit.
\end{remark}

\noindent
The proof first applies the martingale functional central limit theorem to
$\sqrt n M_n$, using convergence of its predictable quadratic variation.
Joint convergence with the initial fluctuation establishes independence
of the limiting Brownian motion and the initial condition. The drift is
then linearised about $x$. The Gronwall estimate from the proof of the
law of large numbers makes the quadratic remainder negligible, and the
continuous mapping theorem for the linear integral equation completes
the proof. The details are given in Appendix~\ref{app:cltproof}.

The limiting SDE is linear. Its solution can be written explicitly
in terms of the fundamental solution of the homogeneous equation
$z'(t)=a(t)z(t)$, namely
\begin{equation}\label{eq:Phi}
 \Phi(t,s)=\exp\left\{\int_s^t a(u)\,\dd u\right\},
 \qquad 0\le s\le t.
\end{equation}

\ifthenelse{\boolean{extendedproofs}}{
\begin{remark}[Student guide to the proof of Theorem~\ref{thm:clt}]
Write
\[
 Z_n(t)=\sqrt n\{X_n(t)-x(t)\}.
\]
The proof has four parts: identify the random input, include the initial
fluctuation in the joint limit, linearise the drift, and justify the passage
to the limit using Gronwall's inequality and the continuous mapping theorem.

\smallskip
\noindent\emph{1. Identify the limiting random input.}
Multiplying the martingale in the fluid representation by $\sqrt n$ gives
$\widetilde M_n=\sqrt nM_n$. Every nonzero jump has magnitude
$n^{-1/2}$ and hence vanishes. Its predictable quadratic variation is
\[
 \langle\widetilde M_n\rangle(t)
 =\int_0^t
 \{c(s)X_n(s)(1-X_n(s))+e(s)X_n(s)\}\,\dd s.
\]
The law of large numbers permits $X_n$ to be replaced uniformly by $x$,
so the bracket converges uniformly in probability to
$\int_0^t\sigma^2(s)\,\dd s$.
Alternative~(b) of the martingale functional central limit theorem then
gives $\widetilde M_n\Rightarrow M$ in $D([0,T])$, where
\[
 M(t)=\int_0^t\sigma(s)\,\dd W(s),
 \qquad 0\le t\le T.
\]

\smallskip
\noindent\emph{2. Include the initial fluctuation.}
The martingale limit must be obtained jointly with $Z_n(0)$. Conditional on
a deterministic initial state $Y_n(0)=y_n$ with $y_n/n\to x_0$, the same
martingale argument gives the same limiting law. This convergence is uniform
over initial states approaching $x_0$; otherwise a contrary sequence of
initial states would contradict the convergence already proved for every
deterministic sequence satisfying $y_n/n\to x_0$. Since the
initial state is independent of the driving Poisson processes, the limiting
Brownian motion is consequently independent of $Z_0$.

\smallskip
\noindent\emph{3. Linearise the deterministic drift.}
Because $F(t,x)=c(t)x(1-x)-e(t)x$ is quadratic,
\[
 \sqrt n\{F(t,X_n(t))-F(t,x(t))\}
 =a(t)Z_n(t)-c(t)n^{-1/2}Z_n(t)^2,
\]
where $a(t)=c(t)\{1-2x(t)\}-e(t)$. The first term is the linear drift of
the limiting diffusion. The second must be shown to vanish; it cannot simply
be discarded because the size of $Z_n$ has not yet been controlled. Its
integral is the remainder
\[
 R_n(t)=-\frac1{\sqrt n}\int_0^t c(s)Z_n(s)^2\,\dd s.
\]

\smallskip
\noindent\emph{4. Control the remainder and pass to the limit.}
The same Lipschitz estimate used in the law of large numbers gives,
after multiplication by $\sqrt n$,
\[
 \sup_{t\le T}|Z_n(t)|
 \le e^{L_TT}\left\{|Z_n(0)|+\sup_{t\le T}|\widetilde M_n(t)|\right\}.
\]
Here $C_T$ and $L_T$ are as in Appendix~\ref{app:llnproof}.
Both terms on the right are bounded in probability: the first by
convergence of the initial fluctuations, the second by Doob's inequality
(or by the martingale limit). Hence the supremum of $|Z_n|$ is bounded
in probability. In particular, the quadratic remainder satisfies
\[
 \sup_{t\le T}|R_n(t)|
 \le \frac{C_TT}{\sqrt n}\sup_{t\le T}|Z_n(t)|^2
 \xrightarrow{\Pp}0.
\]
Thus we have controlled the nonlinear term without stopping the process.

For a real number $b$ and a c\`adl\`ag input path $w$, the linear integral
equation
\[
 z(t)=b+w(t)+\int_0^t a(s)z(s)\,\dd s
\]
has a unique solution. Gronwall's inequality shows that uniformly small
changes in $b$ and $w$ produce uniformly small changes in $z$. In the
Skorokhod $J_1$ topology, convergence to a continuous path implies uniform
convergence. Consequently the solution map is continuous at the limiting
input, and the continuous mapping theorem, together with the negligible
remainder, gives
\[
 Z(t)=Z_0+\int_0^t a(s)Z(s)\,\dd s
       +\int_0^t\sigma(s)\,\dd W(s).
\]
There is no need for a separate tightness argument for $(Z_n)$.

The limit process is Gaussian when $Z_0$ is Gaussian. The word
``Gaussian'' refers to the law of the solution, not merely to the presence
of Brownian motion in the equation.
\end{remark}
}{ }

\begin{corollary}[Explicit Gaussian approximation]\label{cor:gaussian}
With $\Phi$ defined by~\eqref{eq:Phi}, the solution of the limiting SDE has
the representation
\begin{equation}\label{eq:Zexplicit}
 Z(t)=\Phi(t,0)Z_0+
 \int_0^t\Phi(t,s)\sigma(s)\,\dd W(s).
\end{equation}
If $Z_0$ is independent of $W$ and has finite second moment, with mean
$m_0$ and variance $v_0$, then the mean and variance of $Z(t)$ are
\begin{align}
 \E Z(t)&=\Phi(t,0)m_0,\label{eq:meanZ}\\
 \operatorname{Var}(Z(t))&=\Phi(t,0)^2v_0
 +\int_0^t\Phi(t,s)^2\sigma^2(s)\,\dd s.
 \label{eq:varianceZ}
\end{align}
In particular, $v(t)=\operatorname{Var}(Z(t))$ solves
\begin{equation}\label{eq:varianceode}
 v'(t)=2a(t)v(t)+\sigma^2(t),\qquad v(0)=v_0.
\end{equation}
The covariance function is
\begin{equation}\label{eq:covarianceZ}
 \operatorname{Cov}(Z(s),Z(t))=\Phi(t,s)v(s),\qquad 0\le s\le t.
\end{equation}
\end{corollary}

\begin{proof}
Equation~\eqref{eq:Zexplicit} is variation of constants for
\eqref{eq:limitsde}. 
The stochastic integral has mean zero. Since $W$ is independent of
$Z_0$, the two terms in~\eqref{eq:Zexplicit} are independent. The
It\^o isometry \cite[Corollary~3.1.7]{Oksendal2003} therefore gives
\[
 \operatorname{Var}(Z(t))
 =\Phi(t,0)^2 v_0
 +\int_0^t\Phi(t,s)^2\sigma^2(s)\,\dd s.
\]
Differentiating this expression yields
$v'(t)=2a(t)v(t)+\sigma^2(t)$.
For $0\le s\le t$, variation of constants gives
\[
 Z(t)=\Phi(t,s)Z(s)+\int_s^t\Phi(t,u)\sigma(u)\,\dd W(u).
\]
The integral is independent of $Z(s)$, by independence of future
Brownian increments and independence of $Z_0$ and $W$.
Taking covariance with $Z(s)$ proves~\eqref{eq:covarianceZ}.
If $Z_0$ is Gaussian, then for any $k\ge 1$ and $t_1,\ldots,t_k\ge 0$,
the random vector
$\bigl(Z(t_1),\ldots,Z(t_k)\bigr)$
is a linear transformation of $Z_0$, together with a finite collection of
jointly Gaussian stochastic integrals. It is therefore jointly Gaussian,
and hence $Z$ is a Gaussian process.
\end{proof}

\begin{remark}[The constant-coefficient metapopulation model]
Suppose that $c(t)\equiv c$ and $e(t)\equiv e$. The resulting occupancy process is mathematically identical to the standard
stochastic SIS process, with infection and recovery parameters $\lambda=c$
and $\mu=e$.

For $c>0$, write $\rho=e/c$. If $c\ne e$, the fluid limit is
\[
 x(t)=\frac{(1-\rho)x_0}
 {x_0+(1-\rho-x_0)e^{-c(1-\rho)t}},
\]
whereas, if $c=e$, it is $x(t)=x_0/(1+cx_0t)$. If $c=0$, the
solution is $x(t)=x_0e^{-et}$. Thus
Theorem~\ref{thm:lln} contains \cite[Theorem~1]{Pollett2024} as its
constant-coefficient case. In the same setting, Theorem~\ref{thm:clt}
reduces to the classical density-dependent functional central limit
theorem of Kurtz~\cite{Kurtz1971}, with
\[
 \dd Z(t)=\{c(1-2x(t))-e\}Z(t)\,\dd t
 +\sqrt{cx(t)\{1-x(t)\}+ex(t)}\,\dd W(t).
\]
If $c>e$ and the fluid limit is at the positive occupancy equilibrium
$x_*=1-e/c$, this reduces to the Ornstein--Uhlenbeck process governed by
the equation
\[
 \dd Z(t)=-(c-e)Z(t)\,\dd t+\sqrt{2ex_*}\,\dd W(t).
\]
Its stationary variance is $e/c=\rho$. Consequently, for the
metapopulation model near its positive occupancy equilibrium, the
stationary Ornstein--Uhlenbeck approximation suggests
\[
 Y_n\approx N\left(n(1-\rho),\,n\rho\right).
\]
For $0<e<c$, this agrees with the first-order normal approximation
obtained by N\aa sell~\cite{Nasell1996} for the quasi-stationary
distribution of the closed SIS process. Earlier, Kryscio and
Lef\`evre~\cite{KryscioLefevre1989} had applied the finite-time Gaussian
limit to that process and had studied its quasi-stationary distribution
separately. This agreement should not be overinterpreted, since the
central limit theorem proved here applies on fixed time intervals rather
than to large-$t$ conditional behaviour.
\end{remark}

\begin{remark}[Normal approximation]
If $Z_0$ is Gaussian, then at a fixed time $t$ for which $x(t)$ is
bounded away from $0$ and $1$, the limit theorems suggest
\[
 Y_n(t)\approx n x(t)+\sqrt n\,m(t)+\sqrt{nv(t)}\,N,
 \qquad N\sim N(0,1),
\]
where $m(t)=\E Z(t)$ and $v(t)=\operatorname{Var}(Z(t))$. For centred
initial fluctuations, $m(t)=0$. This approximation concerns typical
fluctuations at a fixed time; it does not describe the rare events
governing extinction on much longer time scales in persistence regimes.
\end{remark}

\section{Periodic coefficients}
\label{sec:periodic}

Seasonal variation is a natural source of temporal heterogeneity.
For periodic coefficients, the explicit solution~\eqref{eq:xsolution}
permits a complete persistence--extinction classification in terms of
the average net growth rate over one cycle. In the persistence regime,
the attracting periodic trajectory provides
the natural reference path for the Gaussian fluctuation theory, just as
a positive equilibrium does in the autonomous model.

Assume throughout this section that $c$ and $e$ are positive, continuous
and periodic with common period $P$. Define the average net growth rate by
\begin{equation}\label{eq:averagegrowth}
 \bar r=\frac1P\int_0^P\{c(t)-e(t)\}\,\dd t.
\end{equation}

\begin{proposition}[Persistence and extinction when $c$ and $e$ are periodic]
\label{prop:periodic}
For every $x_0>0$, with $\bar r$ defined by~\eqref{eq:averagegrowth},
the following alternatives hold.
\begin{enumerate}
\item If $\bar r<0$, then $x(t)\to0$ exponentially.
\item If $\bar r=0$, then $x(t)\to0$ at rate $t^{-1}$: the product
$t x(t)$ is bounded above and away from zero for sufficiently large $t$.
\item If $\bar r>0$, there is a unique positive $P$-periodic solution
$x_*(t)$ with $0<x_*(t)<1$, and every positive solution converges to it
exponentially.
\end{enumerate}
\end{proposition}

\begin{proof}
Apply~\eqref{eq:zsolution} over one period. If $z_k=z(kP)$, then
\begin{equation}\label{eq:periodmap}
 z_{k+1}=\rho z_k+q,
 \qquad
 \rho=e^{-P\bar r},
\end{equation}
where
\[
 q=\int_0^P
 \exp\left\{-\int_s^P r(u)\,\dd u\right\}c(s)\,\dd s>0.
\]
If $\bar r>0$, then $0<\rho<1$. The affine map in~\eqref{eq:periodmap}
has the unique positive
fixed point $z_*(0)=q/(1-\rho)$, and its iterates converge exponentially
to that point. Propagating $z_*(0)$ through~\eqref{eq:reciprocal} gives the
unique positive periodic solution $z_*$, and $x_*=1/z_*$. To see that
$x_*$ lies strictly inside the occupancy interval, note that
\[
 1-\rho=\int_0^P
 \exp\left\{-\int_s^P r(u)\,\dd u\right\}r(s)\,\dd s.
\]
Since $c=r+e$ and $e$ is strictly positive,
\[
 q=1-\rho+\int_0^P
 \exp\left\{-\int_s^P r(u)\,\dd u\right\}e(s)\,\dd s>1-\rho.
\]
Thus $z_*(0)>1$. The function $z_*-1$ satisfies
$(z_*-1)'=-r(z_*-1)+e$, so variation of constants shows that
$z_*(t)>1$ for every $t\ge 0$. Hence $0<x_*(t)<1$.

If $t=kP+\tau$, where $0\le\tau\le P$, then
\[
 z(t)-z_*(t)
 =\exp\left\{-\int_{kP}^{kP+\tau}r(u)\,\dd u\right\}
 \{z(kP)-z_*(kP)\}.
\]
The multiplier is bounded uniformly in $\tau$. Moreover, the positive
continuous periodic function~$z_*$ is bounded away from zero. It follows
that convergence of $z$ to $z_*$ at the times $kP$ transfers uniformly over
each successive period and, on taking reciprocals, gives exponential
convergence of $x$ to $x_*$.

For $t=kP+\tau$, $0\le\tau<P$, variation of constants and periodicity give
\[
 z(t)=e^{-R(\tau)}z_k+
 e^{-R(\tau)}\int_0^\tau c(s)e^{R(s)}\,\dd s.
\]
The multiplier of $z_k$ is bounded above and away from zero, and the
second term is nonnegative and bounded, uniformly in $\tau$. If
$\bar r=0$, then $\rho=1$ and $z_k=z_0+kq$. Thus $z(t)$ is of order~$t$, and there exist $b_1,b_2>0$ such that
$b_1/t\le x(t)\le b_2/t$ for all sufficiently large $t$.
If $\bar r<0$, then $\rho>1$ and $z_k$ grows exponentially; the same
within-period bounds give exponential decay of~$x$.
\end{proof}

\begin{remark}[The persistence threshold]
For periodic coefficients, the lower and upper Bohl exponents of $c-e$
coincide with $\bar r$. Proposition~\ref{prop:periodic} therefore gives an
explicit periodic specialisation of the more general deterministic
framework developed by Bustamante and
Robledo~\cite{BustamanteRobledo2026}. At the critical value $\bar r=0$,
extinction is of order $t^{-1}$, as in the autonomous case $c=e$.
\end{remark}

In the persistent regime $\bar r>0$, the fluctuation equation has periodic
coefficients when the deterministic solution is $x_*$. Evaluate
\eqref{eq:alinear} and~\eqref{eq:sigma} along $x_*$. Write these periodic
functions as $a_*(t)$ and $\sigma_*(t)$, and put
$G=\int_0^Pa_*(t)\,\dd t$. Since
\[
 \frac{\dd}{\dd t}\log x_*(t)=r(t)-c(t)x_*(t),
\]
periodicity gives
$\int_0^P c(t)x_*(t)\,\dd t=P\bar r$. Therefore
\begin{equation}\label{eq:Gidentity}
 G=\int_0^P\{r(t)-2c(t)x_*(t)\}\,\dd t
   =-P\bar r<0.
\end{equation}

\ifthenelse{\boolean{extendedproofs}}{
\begin{remark}[Student guide to Proposition~\ref{prop:periodic}]
The reciprocal equation reduces the continuous-time problem to the affine
map obtained after one complete period:
\[
 z_{k+1}=\rho z_k+q,
 \qquad \rho=e^{-P\bar r},\qquad q>0.
\]
The three cases are therefore the familiar three cases for an affine
recursion.
\begin{itemize}
\item If $\bar r>0$, then $0<\rho<1$. The map is a contraction with
fixed point $q/(1-\rho)$. This fixed point generates the unique positive
periodic solution, and every positive solution approaches it.
\item If $\bar r=0$, then $\rho=1$ and $z_k=z_0+kq\to\infty$, so
$x(kP)=1/z_k\to0$. The linear growth of $z_k$ explains the critical,
inverse-time decay of $x$, which the within-period bounds extend to all times.
\item If $\bar r<0$, then $\rho>1$ and $z_k$ grows exponentially, so
$x(kP)$ decays exponentially.
\end{itemize}
Bounds on the coefficients within a single period transfer these
conclusions from the times $kP$ to all $t$. Notice that, in the persistent
case, $x(t)$ approaches a periodic function, which need not be constant.
\end{remark}
}{ }

\begin{corollary}[Attracting periodic Gaussian marginal laws]
\label{cor:periodicGaussian}
Suppose $\bar r>0$ and initialise the fluid limit on the periodic
trajectory, so that $x(t)=x_*(t)$. The limiting fluctuation SDE
\[
 \dd Z(t)=a_*(t)Z(t)\,\dd t+\sigma_*(t)\,\dd W(t)
\]
has a unique $P$-periodic family of marginal distributions, each a
centred Gaussian law.
The corresponding variance is the unique positive $P$-periodic solution
of $v_*'=2a_*v_*+\sigma_*^2$. In particular,
\begin{equation}\label{eq:periodicvariance}
v_*(0)
 =
 \bigl(1-e^{2G}\bigr)^{-1}
 \int_0^P
 \exp\left\{2\int_s^P a_*(u)\,\dd u\right\}
 \sigma_*^2(s)\,\dd s.
\end{equation}
Every solution of the variance equation converges exponentially to $v_*$
when sampled at the same phase. For any initial law independent of $W$,
the law of $Z(kP+\tau)$ converges to the centred Gaussian law with
variance $v_*(\tau)$ for every fixed $0\le\tau<P$ as $k\to\infty$.
\end{corollary}

\begin{proof}
The mean satisfies $m'=a_*m$, so over one period it is multiplied by
$e^G$. By~\eqref{eq:Gidentity}, $G<0$, so its only periodic solution is
$m\equiv0$, and every initial mean converges exponentially to zero when
sampled at the same phase. Variation of constants
for~\eqref{eq:varianceode} over one period gives
\[
 v(P)=e^{2G}v(0)+
 \int_0^P\exp\left\{2\int_s^Pa_*(u)\,\dd u\right\}
 \sigma_*^2(s)\,\dd s.
\]
Since $e^{2G}<1$, this affine map has the unique fixed point
\eqref{eq:periodicvariance} and is a contraction. Together with the
unique periodic mean, this proves the existence and uniqueness of the
$P$-periodic family of Gaussian marginal laws and its attraction at each
fixed phase for Gaussian initial laws. For an arbitrary initial law, the
explicit representation \eqref{eq:Zexplicit} shows that, over one
period, the coefficient of the initial value is multiplied by $e^{G}$.
Since $G<0$, the contribution of the initial condition decays
exponentially when the process is sampled at a fixed phase. The
stochastic-integral term is Gaussian with mean zero, and its variance is
the solution of \eqref{eq:varianceode} with initial value zero. Since
every solution of the variance equation converges exponentially to the
periodic solution $v_*$, the law of the stochastic-integral term
converges at each fixed phase to the centred Gaussian law with variance
$v_*$. Hence, at each fixed phase, the law of $Z$ converges to the
corresponding member of the $P$-periodic family of Gaussian marginal
laws. Any periodic family of marginal laws of this SDE must equal its
own fixed-phase limit, so this also proves uniqueness among arbitrary
periodic families of marginal laws.
\end{proof}

\ifthenelse{\boolean{extendedproofs}}{
\begin{remark}[Student guide to Corollary~\ref{cor:periodicGaussian}]
Along the attracting periodic trajectory $x_*$, the limiting fluctuation
equation has periodic coefficients:
\[
 \dd Z=a_*(t)Z\,\dd t+\sigma_*(t)\,\dd W(t).
\]
Over one period, its homogeneous part multiplies the initial value by
$e^G$, where $G=\int_0^Pa_*(t)\,\dd t<0$. Thus the effect of an initial
fluctuation contracts from period to period.

The variance satisfies the scalar linear equation
\[
 v'=2a_*v+\sigma_*^2.
\]
Variation of constants gives the displayed integral formula. Because the
homogeneous multiplier over one period is $e^{2G}<1$, there is exactly one
periodic solution of the variance equation, obtained by matching the
variance at the beginning and end of a period. Every other variance
converges to it. A centred Gaussian law is determined by its variance, so
this periodic variance determines the unique attracting periodic Gaussian
law.
\end{remark}
}{ }

The attracting periodic solution $x_*$ and the attracting periodic
Gaussian law therefore play analogous roles at the fluid and fluctuation
levels. The former describes the large-system occupancy profile, while
the latter describes the large-time marginal laws of the limiting
fluctuation process when the fluid limit is initialised on that profile.

\subsection{Illustration of the deterministic and Gaussian approximations}
\label{subsec:simulation}

\begin{figure}[htbp]
 \centering
\includegraphics[width=\textwidth]{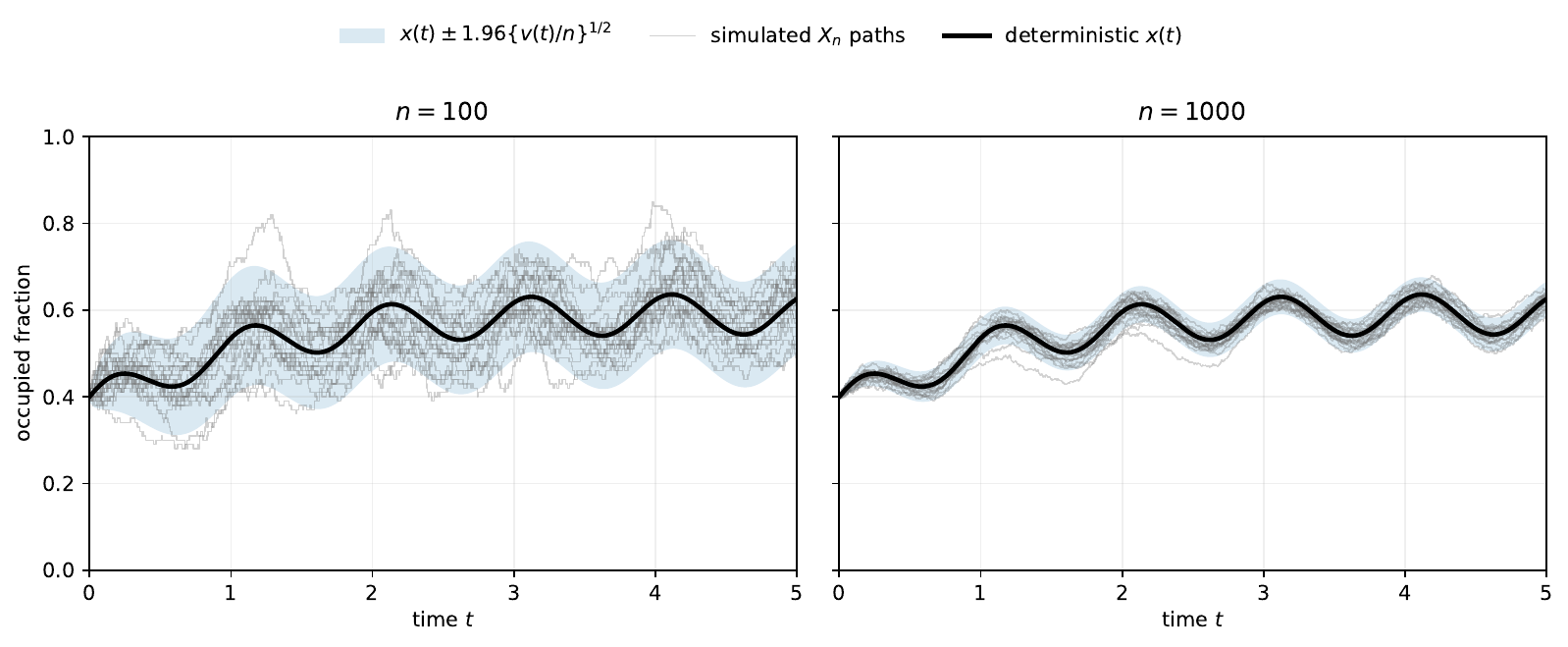}
 \caption{Simulated occupied fractions $X_n=Y_n/n$ under periodically
 varying colonisation and extinction rates, compared with the solution
 $x$ of the nonautonomous Levins equation. Here
 $c(t)=2+\cos(2\pi t)$, $e(t)=0.8+0.3\sin(2\pi t)$, and $x(0)=0.4$.
 Each panel shows 20 independently simulated trajectories. The shaded
 region is the pointwise Gaussian approximation
 $x(t)\mathbin{\pm}1.96\{v(t)/n\}^{1/2}$, where $v$ 
 solves~\eqref{eq:varianceode}. The concentration around~$x$
 becomes more pronounced as the number of patches increases.}
 \label{fig:simulation}
\end{figure}

Figure~\ref{fig:simulation} illustrates the deterministic and Gaussian
approximations for the periodic rates
\[
 c(t)=2+\cos(2\pi t),
 \qquad
 e(t)=0.8+0.3\sin(2\pi t),
\]
with $x(0)=0.4$. Each panel shows 20 independently simulated sample
paths of $X_n=Y_n/n$, obtained by uniformisation, together with the
solution $x$ of~\eqref{eq:nonautonomouslevins}. The shaded region is the
pointwise Gaussian approximation
\[
 x(t)\mathbin{\pm}1.96\{v(t)/n\}^{1/2},
\]
where $v(0)=0$ and $v$ solves~\eqref{eq:varianceode}. The band is
computed for a deterministic initial fluctuation $Z_0=0$, corresponding
to the initial state $Y_n(0)=0.4n$ for the two displayed values of $n$.

The figure illustrates both limit theorems. The stochastic paths
fluctuate around the deterministic trajectory, and the fluctuations are
markedly smaller for $n=1000$ than for $n=100$, in accordance with their
$n^{-1/2}$ scale. Some paths, particularly for $n=100$, lie outside the
shaded region for appreciable periods. This is expected:
the band is a pointwise Gaussian approximation at each fixed time, not a
simultaneous band for an entire trajectory.

\section{Deterministic persistence and stochastic extinction}
\label{sec:longtime}

The stochastic limit theorems and deterministic long-time theory answer
different questions. Theorem~\ref{thm:lln} fixes $T$ and lets $n\to\infty$. It says
that a large finite system follows the deterministic trajectory over a
prescribed ecological horizon. Theorem~\ref{thm:clt} describes fluctuations
of order $n^{-1/2}$ about that trajectory. Neither theorem permits $T$ to
grow arbitrarily with $n$ without further analysis.

Hanski and Gilpin \cite{HanskiGilpin1991} use the term
metapopulation persistence time for the expected time until all local
populations have become extinct. They also emphasise that, in the Levins
setting, the source of colonists is the currently extant collection of local
populations, which may itself disappear, unlike an extinction-immune
mainland in a mainland--island model. This ecological distinction has a
direct finite-state counterpart here.

For every fixed finite $n$, state $0$ is absorbing, but pointwise
positivity of $c(t)$ and $e(t)$ alone does not imply eventual absorption.
For example, if $c(t)=e(t)=e^{-t}$, then, conditional on $Y_n(0)=j\ge 1$,
the probability that no transition ever occurs is
\[
 \exp\left\{-\int_0^\infty
 \left[c(t)j\left(1-\frac jn\right)+e(t)j\right] \,\dd t\right\}>0.
\]
On this event the process remains at $j$ and never reaches $0$.
Additional conditions on the long-time behaviour of the rates are
therefore needed to guarantee absorption. The periodic setting considered
above supplies sufficient conditions.

\begin{proposition}[Almost-sure absorption under periodic rates]
\label{prop:periodicabsorption}
Suppose that $c$ and $e$ are continuous, strictly positive and periodic
with common period $P$. For every $n\ge 1$, every initial time $s\ge 0$,
and every $j\in\{1,\ldots,n\}$,
\[
 \Pp_{s,j}(T_0<\infty)=1,
 \qquad
 T_0:=\inf\{t\ge s:Y_n(t)=0\}.
\]
Indeed, there exist $L<\infty$ and $\delta>0$, independent of $s$ and
$j$, such that
\[
 \Pp_{s,j}(T_0>s+kL)\le(1-\delta)^k,
 \qquad k\ge 0.
\]
In particular, $\E_{s,j}(T_0-s)\le L/\delta<\infty$.
\end{proposition}

\begin{proof}
Set
\[
 e_*:=\min_{0\le t\le P}e(t)>0,\qquad
 e^*:=\max_{0\le t\le P}e(t),\qquad
 c^*:=\max_{0\le t\le P}c(t).
\]
The total transition rate from any state is bounded above by
$n(c^*+e^*)$. Choose $R\ge n(c^*+e^*)$ and construct the chain by
uniformisation with a Poisson process of rate $R$. At each point of this
process, while the chain is in state $\ell\ge 1$, the probability of a
downward transition is
\[
 \frac{e(t)\ell}{R}\ge\frac{e_*}{R}=:p>0.
\]
Fix $L>0$, and let $N_L$ be the number of points of the uniformising
Poisson process in an interval of length $L$. If the chain starts in state
$j\ge 1$, then it reaches $0$ within this interval whenever $N_L\ge n$ and each
of the first $j$ points of the uniformising Poisson process produces a
downward transition. On this event the chain follows
\[
 j\to j-1\to\cdots\to0.
\]
Hence
\[
 \Pp_{s,j}(T_0\le s+L)
 \ge \Pp(N_L\ge n)p^j
 \ge \Pp(N_L\ge n)p^n
 =:\delta>0.
\]
This bound is uniform in the initial time $s$ and the nonzero initial
state $j$. Applying the Markov property successively at
$s+L,s+2L,\ldots$ gives
\[
 \Pp_{s,j}(T_0>s+kL)\le(1-\delta)^k.
\]
Letting $k\to\infty$ proves that $T_0<\infty$ almost surely.
Integrating the tail probability over successive intervals of length $L$
gives
\[
 \E_{s,j}(T_0-s)
 =\int_0^\infty\Pp_{s,j}(T_0>s+u)\,\dd u
 \le L\sum_{k=0}^\infty(1-\delta)^k=\frac{L}{\delta}.
\qedhere
\]
\end{proof}

Thus, under the periodic assumptions, deterministic persistence and
eventual stochastic extinction are not contradictory. They refer to
different orders of limits:
\[
 \lim_{n\to\infty}\quad\hbox{on fixed time intervals},
 \qquad\hbox{versus}\qquad
 \lim_{t\to\infty}\quad\hbox{for fixed }n.
\]
In a persistent deterministic regime, the finite process may spend a
very long time close to the positive equilibrium or periodic orbit
before a rare fluctuation causes absorption. The fluid and Gaussian
limits are established on fixed time intervals and do not, by
themselves, describe metastability or the distribution of extinction
times.

\ifthenelse{\boolean{extendedproofs}}{
\begin{remark}[Student guide to Proposition~\ref{prop:periodicabsorption}]
The proof establishes a probability of absorption during a fixed time
window that is uniform in both the starting time and the nonzero starting
state.

Continuity, strict positivity and periodicity give
$e(t)\ge e_*>0$ and bounded total transition rates. Uniformisation embeds
the chain in a Poisson process of constant rate $R$. At each Poisson point,
while the chain is nonzero, the conditional probability of a downward jump
is at least $p=e_*/R$.

If an interval of length $L$ contains at least $n$ Poisson points and the
first $j$ relevant points are downward moves, a chain starting from state
$j$ reaches zero during that interval. The probability of this event is at
least
\[
 \delta=\Pp\{\operatorname{Poisson}(RL)\ge n\}p^n>0,
\]
independently of the starting time and state. Conditional on survival to
the next interval, the same lower bound applies again by the Markov
property. Hence
\[
 \Pp_{s,j}(T_0>s+kL)\le(1-\delta)^k.
\]
The right-hand side tends to zero, proving almost-sure absorption. It also
shows that the absorption time has a geometric tail on the grid
$s,s+L,s+2L,\ldots$ and therefore finite mean.

The preceding counterexample with $c(t)=e(t)=e^{-t}$ explains why
pointwise positivity alone is insufficient: if the total integrated jump
rate is finite, there can be positive probability that no jump ever occurs.
\end{remark}
}{ }

\section{Discussion}\label{sec:discussion}

This paper derives the time-dependent Levins model as the large-system
limit of a stochastic patch-occupancy model with $n$ patches. It also
identifies the Gaussian limit of the fluctuations about the deterministic
trajectory, thereby providing complementary approximations for the occupied
fraction and its variability on fixed finite time intervals.

Time-dependent colonisation and extinction rates generally preclude a
positive equilibrium. A constant solution $x(t)\equiv x_*$ with
$0<x_*\le 1$ exists if and only if
$e(t)=(1-x_*)c(t)$ for almost every $t$. Otherwise, a positive
persistent solution must vary with time. When the colonisation and
extinction rate functions $c$ and $e$ are positive, continuous and periodic
with common period~$P$, the sign of
\[
 \bar r=\frac1P\int_0^P\{c(t)-e(t)\}\,\dd t
\]
gives a complete classification. If $\bar r\leq0$, every positive solution
tends to zero. If $\bar r>0$, there is a unique positive $P$-periodic
solution, to which every positive solution converges exponentially.
Along that periodic trajectory, the limiting fluctuation equation has a
unique attracting $P$-periodic family of centred Gaussian marginal laws.

The example $c(t)=e(t)=e^{-t}$ shows that strict positivity of the rates
alone does not ensure eventual absorption of the finite process. Beyond
the periodic setting considered here, it is therefore natural to seek
conditions on the time-dependent rates that ensure absorption. A further
direction is to investigate metastability and the distribution and
large-$n$ asymptotics of the absorption time in the periodic
persistence regime, possibly using spectral or large-deviation methods.

The model has a deliberately simple structure. Patches are
exchangeable, each patch is classified only as vacant or occupied,
colonisation occurs at a rate proportional to the number of
occupied--vacant pairs, and each occupied patch has the same local
extinction rate. Patch quality, spatial connectivity, local
population size, rescue effects and correlated environmental events are
therefore not represented. As Etienne~\cite{Etienne2002} emphasises for
the autonomous model, such features can affect both the interpretation
and the accuracy of a patch-occupancy approximation. Their inclusion
would generally require a multitype, spatial or otherwise
higher-dimensional state description.

Further extensions could introduce additional sources of randomness,
quantify the accuracy of the deterministic and Gaussian approximations,
and investigate whether the time-dependent rates can be inferred from
occupancy data. Treating $c$ and $e$ as stochastic processes would
introduce environmental randomness in addition to the demographic
randomness generated by colonisation and local-extinction events, requiring
the two sources of variation to be distinguished. Finite-$n$ error bounds
would provide quantitative versions of the deterministic and Gaussian
approximations. It would also be useful to determine which features of the
rate functions are identifiable when occupancy is observed incompletely.

\appendix

\section{Proof of the functional law of large numbers}
\label{app:llnproof}

\begin{proof}[Proof of Theorem~\ref{thm:lln}]
Fix $T<\infty$ and write
\[
 C_T=\mathop{\rm ess\,sup}_{0\le t\le T}c(t),
 \qquad
 E_T=\mathop{\rm ess\,sup}_{0\le t\le T}e(t).
\]
For $x,y\in[0,1]$, the map $u\mapsto u(1-u)$ is Lipschitz with
constant $1$, and hence
\[
 |F(t,x)-F(t,y)|
 \le (C_T+E_T)|x-y|
 =L_T|x-y|
\]
for almost every $t\in[0,T]$, where $L_T=C_T+E_T$.
Using \eqref{eq:bracketMn} and $0\le X_n\le 1$, we obtain
\[
 \E|M_n(T)|^2
 =\E\langle M_n\rangle(T)
 \le \frac{T(C_T+E_T)}{n}.
\]
Hence, by Doob's $L^2$ maximal inequality
\cite[Theorem~52.6]{RogersWilliams2000},
\begin{equation}\label{eq:doob}
 \E\left[\sup_{0\le t\le T}|M_n(t)|^2\right]
 \le 4\E|M_n(T)|^2
 \le \frac{4T(C_T+E_T)}{n}.
\end{equation}
Subtracting~\eqref{eq:integralode} from~\eqref{eq:semimartingale} gives
\[
 |X_n(t)-x(t)|
 \le |X_n(0)-x_0|+\sup_{s\le t}|M_n(s)|
 +L_T\int_0^t|X_n(s)-x(s)|\,\dd s.
\]
Thus, by Gronwall's inequality,
\begin{equation}\label{eq:llnbound}
 \sup_{0\le t\le T}|X_n(t)-x(t)|
 \le e^{L_TT}
 \left\{|X_n(0)-x_0|
 +\sup_{0\le t\le T}|M_n(t)|\right\}.
\end{equation}
The convergence in probability asserted in~\eqref{eq:lln} follows from
the assumed initial convergence and~\eqref{eq:doob}. Squaring~\eqref{eq:llnbound}, using
$(u+v)^2\le2u^2+2v^2$, and applying~\eqref{eq:doob} gives
\[
 \E\left[\sup_{0\le t\le T}|X_n(t)-x(t)|^2\right]
 \le 2e^{2L_TT}\left\{
 \E|X_n(0)-x_0|^2+\frac{4T(C_T+E_T)}{n}
 \right\}.
\]
Since $X_n(0),x_0\in[0,1]$, the convergence
$X_n(0)\xrightarrow{\Pp}x_0$ implies
$\E|X_n(0)-x_0|^2\to0$. This proves~\eqref{eq:l2lln}.
\end{proof}

\section{Proof of the functional central limit theorem}
\label{app:cltproof}

\begin{proof}[Proof of Theorem~\ref{thm:clt}]
Put $\widetilde M_n=\sqrt nM_n$. The proof proceeds in four steps.
(1) The martingale functional central limit theorem shows that
$\widetilde M_n$ converges to the continuous Gaussian martingale $M$
given by
\[
 M(t)=\int_0^t \sigma(s)\,\dd W(s),
 \qquad 0\le t\le T.
\]
(2) Conditioning on the initial state establishes the joint
convergence
$\bigl(Z_n(0),\widetilde M_n\bigr)\Rightarrow (Z_0,M)$,
and shows that the Brownian motion defining $M$ may be taken independent
of $Z_0$. (3) The drift is linearised about $x$, leaving a quadratic
remainder. Finally, (4) the Lipschitz estimate from Appendix~\ref{app:llnproof}
shows that the remainder is negligible, and the continuous mapping theorem
for the linear integral equation gives convergence to the stated SDE.

The independence assumption is used below in the second step. From~\eqref{eq:semimartingale},
\[
 Z_n(t)=Z_n(0)+\int_0^t
 \sqrt n\{F(s,X_n(s))-F(s,x(s))\}\,\dd s+\widetilde M_n(t).
\]
Since $F$ is quadratic in its second argument, the Taylor expansion is exact:
\[
 \sqrt n\{F(s,X_n(s))-F(s,x(s))\}
 =a(s)Z_n(s)-\frac{c(s)}{\sqrt n}Z_n(s)^2.
\]
Thus
\begin{equation}\label{eq:Zn}
 Z_n(t)=Z_n(0)+\int_0^ta(s)Z_n(s)\,\dd s
 -\frac1{\sqrt n}\int_0^tc(s)Z_n(s)^2\,\dd s
 +\widetilde M_n(t).
\end{equation}
Accordingly, we establish joint convergence of $Z_n(0)$ and
$\widetilde M_n$ and show that the quadratic remainder is negligible.
Since $Z_n(0)\Rightarrow Z_0$, the initial fluctuations are tight and
$X_n(0)-x_0=Z_n(0)/\sqrt n\xrightarrow{\Pp}0$, so the hypotheses of
Theorem~\ref{thm:lln} hold.

\smallskip
\noindent\emph{Step 1: Convergence of the martingale term.}
Since the compensator in~\eqref{eq:semimartingale} is continuous,
$M_n$ has the same jumps as $X_n$. Consequently, every nonzero jump of
$\widetilde M_n=\sqrt nM_n$ has magnitude $n^{-1/2}$, and hence
\[
 \sup_{t\le T}|\Delta\widetilde M_n(t)|
 \le n^{-1/2}\to0.
\]
Moreover, if $g(t,u)=c(t)u(1-u)+e(t)u$, then
\begin{equation}\label{eq:brackettilde}
 \langle\widetilde M_n\rangle(t)
 =\int_0^t g(s,X_n(s))\,\dd s.
\end{equation}
On $[0,T]$, the function $g(t,\cdot)$ is Lipschitz uniformly in $t$.
Thus, for a finite constant $K_T$, Theorem~\ref{thm:lln} (in
particular \eqref{eq:lln}) gives
\[
 \sup_{t\le T}\left|
 \langle\widetilde M_n\rangle(t)
 -\int_0^t\sigma^2(s)\,\dd s
 \right|
 \le K_TT\sup_{s\le T}|X_n(s)-x(s)|
 \xrightarrow{\Pp}0.
\]
Thus the predictable quadratic variation converges to the deterministic
function
\[
 A(t)=\int_0^t\sigma^2(s)\,\dd s.
\]
We apply alternative~(b) of the martingale functional central limit theorem
\cite[Chapter~7, Theorem~1.4]{EthierKurtz1986}, taking
$A_n=\langle\widetilde M_n\rangle$. The processes $(A_n)$ are continuous,
nondecreasing and start at zero. By the definition of the predictable
quadratic variation, $\widetilde M_n^2-A_n$ is a martingale. Moreover,
\[
 \E\sup_{t\le T}|\Delta\widetilde M_n(t)|^2
 \le \frac1n\to0.
\]
We have already shown that $A_n\to A$ uniformly in probability. The theorem therefore
gives
\[
 \widetilde M_n\Rightarrow M
 \quad\text{in }D([0,T]),
\]
where $M$ is the continuous Gaussian martingale defined above, whose
predictable quadratic variation is $A$.

\smallskip
\noindent\emph{Step 2: Joint convergence with the initial fluctuation.}
Convergence of the martingale term alone is insufficient because the limiting
equation also contains the possibly random initial value $Z_0$. We must
establish joint convergence and identify the dependence between the two
limiting terms. For $y\in\{0,\ldots,n\}$, let $\Pp_y^{(n)}$ and $\E_y^{(n)}$ denote
probability and expectation for the process with deterministic initial state
$Y_n(0)=y$. If $(y_n)$ is any deterministic sequence satisfying
${y_n}/{n}\to x_0$,
then the preceding argument under $\Pp_{y_n}^{(n)}$ applies to the process
started from $y_n/n$. Indeed, continuous dependence on the initial condition
implies that the corresponding deterministic solutions converge uniformly on
$[0,T]$ to $x$. The predictable quadratic variations therefore converge
uniformly in probability to $A$, and the martingale functional central limit
theorem gives
\[
 \mathcal L_{\Pp_{y_n}^{(n)}}(\widetilde M_n)
 \Rightarrow \mathcal L(M).
\]
The limiting law does not depend on the chosen sequence $(y_n)$.

As noted above, $X_n(0)\xrightarrow{\Pp}x_0$. Choose a
deterministic sequence $\delta_n\downarrow0$ such that
\[
 \Pp\{|X_n(0)-x_0|>\delta_n\}\to0.
\]
We next make the martingale convergence uniform over deterministic
initial states approaching~$x_0$. For every bounded continuous
functional $f$ on $D([0,T])$,
\[
 \sup_{\substack{0\le y\le n\\|y/n-x_0|\le\delta_n}}
 \left|
 \E_y^{(n)}f(\widetilde M_n)-\E f(M)
 \right|\to0.
\]
Otherwise, there would be a subsequence $(n_k)$ and deterministic
states $y_{n_k}\in\{0,\ldots,n_k\}$ with
$|y_{n_k}/n_k-x_0|\le\delta_{n_k}$ for which the displayed difference
remained bounded away from zero. Since $\delta_{n_k}\to0$, we would have
$y_{n_k}/n_k\to x_0$, contradicting the convergence just proved for
every deterministic sequence of initial states approaching $x_0$.
Because $X_n(0)$ is independent of the driving Poisson processes,
conditioning on $Y_n(0)=y$ gives the law $\Pp_y^{(n)}$ for the
subsequent dynamics. Let $h$ be a bounded continuous function on $\R$,
and let $f$ be a bounded continuous functional on $D([0,T])$. The
contribution from the event
$\{|X_n(0)-x_0|>\delta_n\}$ is bounded in absolute value by
\[
 2\|h\|_\infty\|f\|_\infty
 \Pp\{|X_n(0)-x_0|>\delta_n\},
\]
which tends to zero. On the complementary event the uniform convergence
just established bounds the difference by a quantity tending to zero.
Consequently,
\[
 \E\{h(Z_n(0))f(\widetilde M_n)\}
 -\E\{h(Z_n(0))\}\E f(M)\to0.
\]
Since $Z_n(0)\Rightarrow Z_0$, it follows that
\[
 \E\{h(Z_n(0))f(\widetilde M_n)\}
 \to
 \E h(Z_0)\E f(M).
\]
The right-hand side is the expectation of $h(Z_0)f(M)$ when $Z_0$
and $M$ are independent. Since the two marginal sequences are tight
and products of bounded continuous functions determine probability
measures on $\R\times D([0,T])$, every subsequential joint limit has
the independent product law. Hence
\begin{equation}\label{eq:martclt}
 \bigl(Z_n(0),\widetilde M_n\bigr)
 \Rightarrow
 \bigl(Z_0,M\bigr),
\end{equation}
where $Z_0$ and $M$ are independent. The process $M$ may be represented
using a Brownian motion $W$ independent of $Z_0$.

\smallskip
\noindent\emph{Step 3: Linearisation of the drift.}
Equation~\eqref{eq:Zn} gives the required linear drift $a(t)Z_n(t)$ together
with the remainder
\[
 R_n(t)=-\frac1{\sqrt n}\int_0^t c(s)Z_n(s)^2\,\dd s.
\]
It remains to show that the remainder vanishes uniformly in probability
and to pass to the limit in the resulting linear integral equation.

\smallskip
\noindent\emph{Step 4: Control of the remainder and convergence.}
Multiplying the Gronwall estimate~\eqref{eq:llnbound} by $\sqrt n$ gives
\begin{equation}\label{eq:fluctuationbound}
 \sup_{t\le T}|Z_n(t)|
 \le e^{L_TT}\left\{|Z_n(0)|+
 \sup_{t\le T}|\widetilde M_n(t)|\right\}.
\end{equation}
Here $C_T$, $E_T$ and $L_T$ are as in Appendix~\ref{app:llnproof}. By
\eqref{eq:doob},
\[
 \E\sup_{t\le T}|\widetilde M_n(t)|^2\le 4T(C_T+E_T).
\]
Since $Z_n(0)\Rightarrow Z_0$, both terms on the right of
\eqref{eq:fluctuationbound} are bounded in probability. Consequently,
\[
 \sup_{t\le T}|Z_n(t)|=O_{\Pp}(1),
 \qquad
 \sup_{t\le T}|R_n(t)|
 \le \frac{C_TT}{\sqrt n}\sup_{t\le T}|Z_n(t)|^2
 \xrightarrow{\Pp}0.
\]

To pass to the limit, for $b\in\R$ and $w\in D([0,T])$ define
$\Gamma(b,w)$ to be the unique c\`adl\`ag solution of
\[
 z(t)=b+w(t)+\int_0^t a(s)z(s)\,\dd s.
\]
Existence and uniqueness follow from successive approximation for this
linear integral equation. If $z_i=\Gamma(b_i,w_i)$, $i=1,2$, then,
with $B_T=\sup_{t\le T}|a(t)|$, Gronwall's inequality gives
\[
 \sup_{t\le T}|z_1(t)-z_2(t)|
 \le e^{B_TT}\left\{|b_1-b_2|+
 \sup_{t\le T}|w_1(t)-w_2(t)|\right\}.
\]
Thus $\Gamma$ is continuous at every $(b,w)$ with $w$ continuous,
when both path spaces are equipped with the Skorokhod $J_1$ topology:
convergence in that topology to a continuous path implies uniform
convergence. The map is measurable (for example, by successive
approximation and measurability of the coordinate evaluations).

By~\eqref{eq:martclt}, the uniform negligibility of $R_n$, and Slutsky's
theorem,
\[
 (Z_n(0),\widetilde M_n+R_n)\Rightarrow (Z_0,M).
\]
Indeed, the $J_1$ distance between $\widetilde M_n+R_n$ and
$\widetilde M_n$ is bounded by the uniform norm of $R_n$.
Equation~\eqref{eq:Zn} reads $Z_n=\Gamma(Z_n(0),\widetilde M_n+R_n)$.
Since $M$ is continuous almost surely, the continuous mapping theorem gives
\[
 Z_n\Rightarrow\Gamma(Z_0,M)=Z\quad\text{in }D([0,T]).
\]
Equivalently,
\[
 \dd Z(t)=a(t)Z(t)\,\dd t+\sigma(t)\,\dd W(t),
 \qquad Z(0)=Z_0,
\]
where $W$ is independent of $Z_0$. The linear integral equation has a
unique solution, which is continuous. This proves the asserted convergence
without a separate tightness argument for $(Z_n)$.
\end{proof}

\section*{Acknowledgements}

The author thanks Gonzalo Robledo Veloso and Rodrigo Ramos-Jiliberto
for correspondence concerning Verhulst's population-modelling papers,
including Spanish translations and helpful commentary on their
historical context.

\section*{Funding}

The author received no specific funding for this work.

\section*{Competing interests}

The author declares no competing interests.

\section*{Data and code availability}

No empirical data were used in this study. The code used to generate
Figure~\ref{fig:simulation} is available from the author on request.

\section*{Use of AI-assisted technologies}

The author used Microsoft Copilot and ChatGPT, GPT-based generative AI
tools, to assist with coding, phrasing, exposition, checks of intermediate
calculations, and review and revision of the mathematical arguments.
The author takes full responsibility for the content of the paper.


\begin{thebibliography}{99}

\bibitem{AndersonKurtz2015}
D.~F. Anderson and T.~G. Kurtz.
\newblock \emph{Stochastic Analysis of Biochemical Systems}.
\newblock Mathematical Biosciences Institute Lecture Series, volume~1.2.
\newblock Springer, Cham, 2015.
\newblock \url{https://doi.org/10.1007/978-3-319-16895-1}.

\bibitem{BustamanteRobledo2026}
R.~Bustamante and G.~Robledo.
\newblock Generalizing the Levins metapopulation model onto time varying
colonization and extinction rates.
\newblock \emph{Journal of Mathematical Biology},
93:67, 2026.
\newblock \url{https://doi.org/10.1007/s00285-026-02485-0}.

\bibitem{Etienne2002}
R.~S. Etienne.
\newblock A scrutiny of the Levins metapopulation model.
\newblock \emph{Comments on Theoretical Biology}, 7:257--281, 2002.

\bibitem{EthierKurtz1986}
S.~N. Ethier and T.~G. Kurtz.
\newblock \emph{Markov Processes: Characterization and Convergence}.
\newblock Wiley, New York, 1986.
\newblock \url{https://doi.org/10.1002/9780470316658}.

\bibitem{HanskiGilpin1991}
I.~Hanski and M.~Gilpin.
\newblock Metapopulation dynamics: brief history and conceptual domain.
\newblock \emph{Biological Journal of the Linnean Society},
42:3--16, 1991.
\newblock \url{https://doi.org/10.1111/j.1095-8312.1991.tb00548.x}.

\bibitem{KermackMcKendrick1932}
W.~O. Kermack and A.~G. McKendrick.
\newblock Contributions to the mathematical theory of epidemics. II. The
problem of endemicity.
\newblock \emph{Proceedings of the Royal Society of London. Series A},
138:55--83, 1932.
\newblock \url{https://doi.org/10.1098/rspa.1932.0171}.

\bibitem{Kurtz1971}
T.~G. Kurtz.
\newblock Limit theorems for sequences of jump Markov processes
approximating ordinary differential processes.
\newblock \emph{Journal of Applied Probability}, 8:344--356, 1971.
\newblock \url{https://doi.org/10.2307/3211904}.
\bibitem{KryscioLefevre1989}
R.~J. Kryscio and C. Lef\`evre.
\newblock On the extinction of the S-I-S stochastic logistic epidemic.
\newblock \emph{Journal of Applied Probability}, 26:685--694, 1989.
\newblock \url{https://doi.org/10.2307/3214378}.
\bibitem{Nasell1996}
I. N\aa sell.
\newblock The quasi-stationary distribution of the closed endemic SIS model.
\newblock \emph{Advances in Applied Probability}, 28:895--932, 1996.
\newblock \url{https://doi.org/10.2307/1428186}.
\bibitem{Levins1969}
R.~Levins.
\newblock Some demographic and genetic consequences of environmental
heterogeneity for biological control.
\newblock \emph{Bulletin of the Entomological Society of America},
15:237--240, 1969.
\newblock \url{https://doi.org/10.1093/besa/15.3.237}.

\bibitem{Oksendal2003}
B.~{\O}ksendal.
\newblock \emph{Stochastic Differential Equations:
An Introduction with Applications}.
\newblock Sixth edition, Springer, Berlin, 2003.

\bibitem{Pollett2024}
P.~K. Pollett.
\newblock An SIS epidemic model with individual variation.
\newblock \emph{Mathematical Biosciences and Engineering},
21:5446--5455, 2024.
\newblock \url{https://doi.org/10.3934/mbe.2024240}.
\bibitem{RogersWilliams2000}
L.~C.~G. Rogers and D. Williams.
\emph{Diffusions, Markov Processes and Martingales. Volume 1: Foundations},
2nd ed., Cambridge University Press, Cambridge, 2000.

\bibitem{Verhulst1845}
P.-F. Verhulst.
\newblock Recherches math\'ematiques sur la loi d'accroissement de la
population.
\newblock \emph{Nouveaux M\'emoires de l'Acad\'emie Royale des Sciences et
Belles-Lettres de Bruxelles}, 18:1--42, 1845.
\newblock Read to the Academy on 30 November 1844.

\bibitem{Walter1998}
W.~Walter.
\newblock \emph{Ordinary Differential Equations}.
\newblock Graduate Texts in Mathematics, volume 182.
\newblock Springer, New York, 1998.

\end{thebibliography}
\end{document}